\documentclass{article}

\PassOptionsToPackage{numbers,sort&compress}{natbib}

  \usepackage[preprint]{neurips_2026}      %

\usepackage[utf8]{inputenc}
\usepackage[T1]{fontenc}
\usepackage{hyperref}
\usepackage{url}
\usepackage{booktabs}
\usepackage{amsfonts}
\usepackage{amsmath}
\usepackage{nicefrac}
\usepackage{microtype}
\usepackage{xcolor}
\usepackage{colortbl}
\usepackage{graphicx}
\usepackage{subcaption}
\usepackage{tikz}
\usetikzlibrary{arrows.meta, calc, positioning}

\graphicspath{{figures/}}

\newcommand{\blue}[1]{\textcolor{blue}{#1}}
\newcommand{\red}[1]{\textcolor{red}{#1}}

\title{Aria-Structure: Methods for Structural Reasoning in Music}

\author{%
 Dario Soatto\textsuperscript{*} \quad  Alexander Spangher\textsuperscript{*} \quad Matthew Caren \quad Judy Fan \quad Diyi Yang \\
  Stanford University \\
  \texttt{\{soatto, alexspan, mcaren, jefan, diyiy\}@stanford.edu} \\
}

\begin{document}

\maketitle

\begin{abstract}

We introduce \textit{Aria-Structure}, a multi-turn musical system that allows users to interact with music models in a chat-like format: users supply a prompt (on a piano), the model generates completions, and \textit{then}, the users can interrupt with secondary, follow-up themes. The system flexibly interweaves these into larger musical structures. As such, Aria-Structure enables both (1) \textit{co-creation} of music structures as well as (2) \textit{structure-infilling} from human musical ideas. Aria-Structure is built off of \textit{Aria}, a state-of-the-art, autoregressive music model; Aria, however, was not trained to handle complex multi-turn interactions or interruptions. Motivated by recent post-training and inference-time techniques in language modeling, we compare three different mechanisms for building this system: %
(1) a context-surgery baseline, whereby the system deterministically completes the interruption for a set amount of time before switching back to continuing earlier prompts. (2) a linear interpolation approach, where the system uses an inference-time technique (called Classifier-Free Guidance) to flexibly transition between interjections based on planned schedules. (3) a model fine-tuned on a recipe of mined interruption data. We find through preference-pair evaluations that fine-tuned transition models are preferred (win-rate 75\%, vs.\ 40\% for the base model). Aria-Structure points toward more naturalistic interaction with creative systems. Going forward, we intend to support larger-scale structural reasoning --- moving from single-turn interactions to multi-turn sequences --- so that artists can experiment with, ideate on, and create more complex musical structures.\footnote{Samples of generation here: \href{https://drive.google.com/drive/folders/11BD-zcN3vO10bfA2g-8JMLky2cEdcSuo?usp=sharing}{[Google Drive]}. Code, model weights and listening tests: \url{https://github.com/alex2awesome/aria-structure}. \blue{LOW Beep} indicates interruption start, \red{HIGH Beep} indicates end of B prompt and beginning of \textit{Aria-Structure} generation. * indicates co-first authorship.}

\end{abstract}

\section{Introduction}

State-of-the-art music generation systems, inspired by modern language models, have increasingly taken generalist, autoregressive approaches to musical sequence modeling in recent years: they use transformer-based architectures pretrained on musical datasets to produce coherent single-turn interaction patterns of (prompt, completion). One such model, \textit{Aria} \citep{bradshaw2025scaling}, is an autoregressive symbolic music model pretrained on massive, web-scale datasets and operationalized, in \textit{Aria-Duet} \citep{bradshaw2025ghost}, as a dynamic player system that takes in user prompts (i.e. short musical phrases, played on a piano) and produces continuations.

Researchers have noted \cite{louie2020novice, mccormack2019silent, huang2020aisong, thelle2022jamming, krol2025codesign} that a musical tool that is genuinely \textit{useful} for \textit{co-creation} can support: (1) \textit{co-equal jamming} \citep{pachet2003continuator, benetatos2020bachduet, wu2024adaptive, blanchard2025jam_bot} that matches a user's melodies with its own creations, or (2) an \textit{implementation partner} that stitches together human-supplied melodies into larger musical structures \citep{spangher2022sequentially}. The first goal points towards a system that can be interrupted and still robustly maintain musical ideas in a ``dialogue''; the second points towards a system that can understand how melodies fit together into a larger whole. Both, together, demand a model with deeper \textit{structural awareness} of musical forms and user intent.  

How can we get there? We draw a parallel with modern language modeling capabilities: while pretrained \textit{base} models are of limited use to ordinary users, language models with \textit{instruction-tuning} \citep{ouyang2022training, wei2022finetuned, mishra2022cross} are capable of conversational patterns (i.e. multi-turn user interactions that include interruption, questioning, side-points and threads) as well as planner-and-executor guidance (i.e. requests from users to compose larger pieces and follow outlines). 
\footnote{By \textit{structural awareness}, we specifically mean the models' capacity to understand not just the local generation but the larger macro-structure and context of creative generation: a piece's start, middle, and finish; how different thematic elements represent primary or secondary ideas and come together. This, in linguistics, is known as a work's \textit{discourse} structure \citep{mann1988rhetorical, vandijk1988news}. \textit{Discourse structure} in language refers to any formal structure that a piece of writing follows (e.g. an \textit{essay form} in critical writing or an \textit{inverse pyramid} form in journalism). In music, \textit{discourse} emerges in both written or oral musical traditions as \textit{structural planning} (e.g. the creation of Sonata forms, ABA structures etc.) \citep{bhandari2024motifs}; and \textit{reincorporation} (i.e. the callback of earlier material that makes improvisations feel composed rather than wandering) \citep{johnstone1979impro}.}

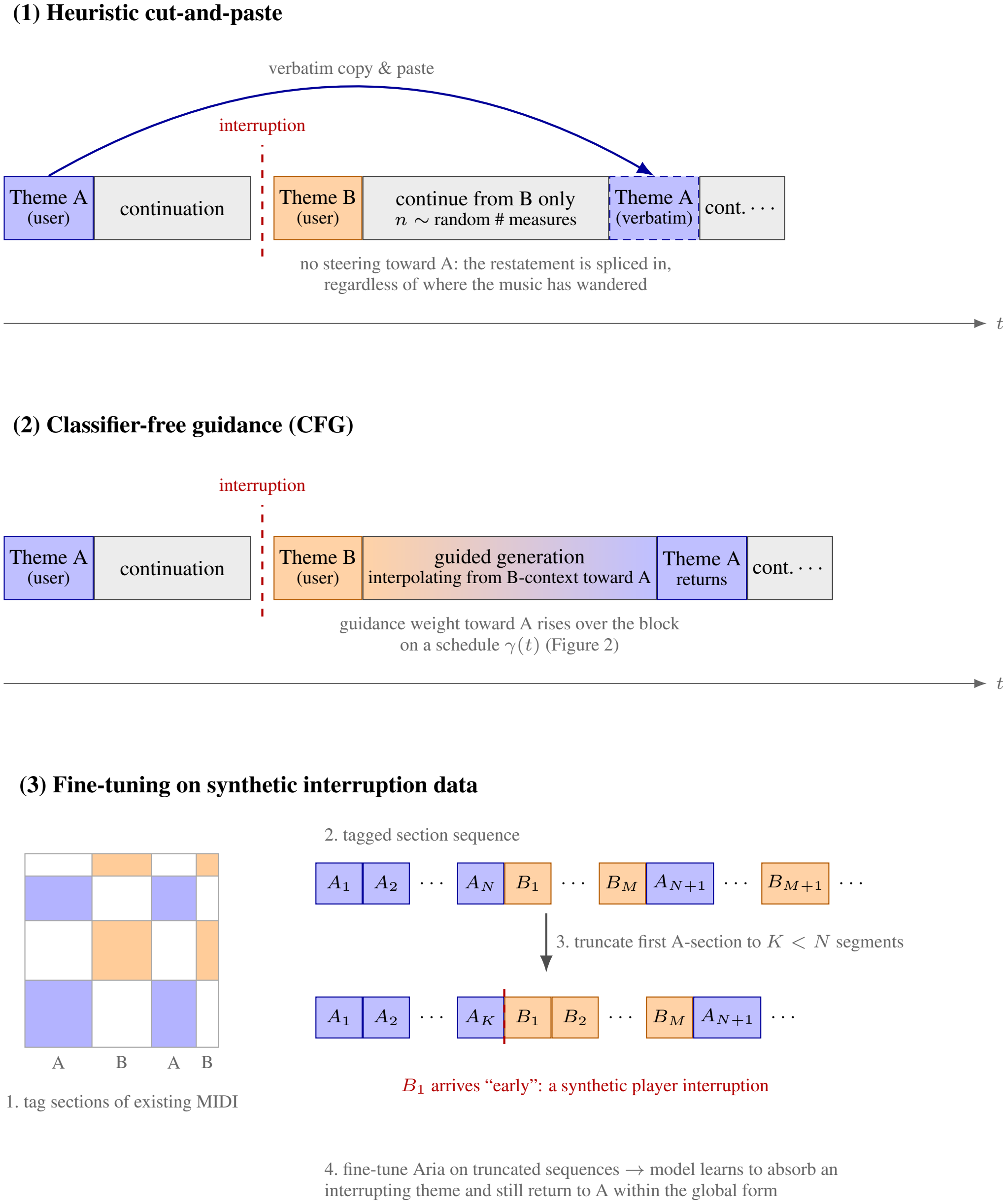
\begin{figure}[p]
	\centering
	\tikzset{
		blk/.style={draw, minimum height=0.85cm, anchor=west, inner sep=2pt,
			align=center, font=\footnotesize},
		userA/.style={blk, fill=blue!25, draw=blue!60!black},
		userB/.style={blk, fill=orange!35, draw=orange!70!black},
		genblk/.style={blk, fill=gray!15, draw=gray!50!black},
		returnA/.style={blk, fill=blue!25, draw=blue!60!black, densely dashed},
		tok/.style={draw, minimum width=0.62cm, minimum height=0.55cm, inner sep=1pt,
			font=\scriptsize, anchor=west},
		tokA/.style={tok, fill=blue!25, draw=blue!60!black},
		tokB/.style={tok, fill=orange!35, draw=orange!70!black},
		tokd/.style={tok, draw=none},
		note/.style={font=\scriptsize, text=black!60, align=center},
		panel/.style={font=\small\bfseries, anchor=west},
		interrupt/.style={red!70!black, dashed, thick},
		>=Latex
	}
	\begin{tikzpicture}
		\node[panel] at (0, 2.6) {(1) Heuristic cut-and-paste};
		\node[userA]  (a1) at (0,0) {Theme A\\[-2pt]\scriptsize(user)};
		\node[genblk, right=0mm of a1, minimum width=2.1cm] (c1) {continuation};
		\node[userB, right=3mm of c1] (b1) {Theme B\\[-2pt]\scriptsize(user)};
		\node[genblk, right=0mm of b1, minimum width=3.3cm] (g1)
		{continue from B only\\[-2pt]\scriptsize$n \sim$ random \# measures};
		\node[returnA, right=0mm of g1] (r1) {Theme A\\[-2pt]\scriptsize(verbatim)};
		\node[genblk, right=0mm of r1, minimum width=1.1cm] (e1) {cont.\,$\cdots$};
		\draw[interrupt] ($(c1.east)!0.5!(b1.west)$) ++(0,-0.65) -- ++(0,1.5)
		node[above, note, text=red!70!black] {interruption};
		\draw[->, blue!60!black, thick]
		(a1.north) to[out=30, in=150]
		node[midway, above, note] {verbatim copy \& paste} (r1.north);
		\node[note, below=1mm of g1] {no steering toward A: the restatement is spliced in,\\
			regardless of where the music has wandered};
		\draw[->, black!60] (0,-1.55) -- (13.2,-1.55) node[right, note] {$t$};
	\end{tikzpicture}
	
	\vspace{9mm}
	
	\begin{tikzpicture}
		\node[panel] at (0, 1.9) {(2) Classifier-free guidance (CFG)};
		\node[userA]  (a2) at (0,0) {Theme A\\[-2pt]\scriptsize(user)};
		\node[genblk, right=0mm of a2, minimum width=2.1cm] (c2) {continuation};
		\node[userB, right=3mm of c2] (b2) {Theme B\\[-2pt]\scriptsize(user)};
		\node[blk, right=0mm of b2, minimum width=3.9cm,
		left color=orange!35, right color=blue!25, draw=gray!50!black] (g2)
		{guided generation\\[-2pt]\scriptsize interpolating from B-context toward A};
		\node[userA, right=0mm of g2] (r2) {Theme A\\[-2pt]\scriptsize returns};
		\node[genblk, right=0mm of r2, minimum width=1.1cm] (e2) {cont.\,$\cdots$};
		\draw[interrupt] ($(c2.east)!0.5!(b2.west)$) ++(0,-0.65) -- ++(0,1.5)
		node[above, note, text=red!70!black] {interruption};
		\node[note, below=1mm of g2] {guidance weight toward A rises over the block\\
			on a schedule $\gamma(t)$ (Figure~\ref{fig:schedules})};
		\draw[->, black!60] (0,-1.55) -- (13.2,-1.55) node[right, note] {$t$};
	\end{tikzpicture}
	
	\vspace{9mm}
	
	\begin{tikzpicture}
		\path (0,0) -- (13.55,0);
		\node[panel] at (0, 3.4) {(3) Fine-tuning on synthetic interruption data};
		\begin{scope}[shift={(0.2,-0.1)}]
			\fill[blue!30] (0,0)     rectangle (0.9,0.9);
			\fill[blue!30] (0,1.7)   rectangle (0.9,2.3);
			\fill[blue!30] (1.7,0)   rectangle (2.3,0.9);
			\fill[blue!30] (1.7,1.7) rectangle (2.3,2.3);
			\fill[orange!40] (0.9,0.9) rectangle (1.7,1.7);
			\fill[orange!40] (0.9,2.3) rectangle (1.7,2.6);
			\fill[orange!40] (2.3,0.9) rectangle (2.6,1.7);
			\fill[orange!40] (2.3,2.3) rectangle (2.6,2.6);
			\draw[gray!70] (0,0) rectangle (2.6,2.6);
			\foreach \x in {0.9, 1.7, 2.3} {
				\draw[gray!70] (\x,0) -- (\x,2.6);
				\draw[gray!70] (0,\x) -- (2.6,\x);
			}
			\node[note] at (0.45,-0.2)  {A};
			\node[note] at (1.3,-0.2)   {B};
			\node[note] at (2.0,-0.2)   {A};
			\node[note] at (2.45,-0.2)  {B};
			\node[note, align=center] at (1.3,-0.75)
			{1.\ tag sections of existing MIDI};
		\end{scope}
		\node[tokA] (s1) at (4.1, 2.1) {$A_1$};
		\node[tokA, right=0mm of s1] (s2) {$A_2$};
		\node[tokd, right=0mm of s2] (s3) {$\cdots$};
		\node[tokA, right=0mm of s3] (s4) {$A_N$};
		\node[tokB, right=0mm of s4] (s5) {$B_1$};
		\node[tokd, right=0mm of s5] (s6) {$\cdots$};
		\node[tokB, right=0mm of s6] (s7) {$B_M$};
		\node[tokA, right=0mm of s7, minimum width=0.9cm] (s8) {$A_{N+1}$};
		\node[tokd, right=0mm of s8] (s9) {$\cdots$};
		\node[tokB, right=0mm of s9, minimum width=0.9cm] (s10) {$B_{M+1}$};
		\node[tokd, right=0mm of s10] (s11) {$\cdots$};
		\node[note, anchor=south west] at (4.1, 2.5) {2.\ tagged section sequence};
		\draw[->, thick, black!70] (7.2, 1.7) -- (7.2, 0.9)
		node[midway, right, note] {3.\ truncate first A-section to $K < N$ segments};
		\node[tokA] (u1) at (4.1, 0.3) {$A_1$};
		\node[tokA, right=0mm of u1] (u2) {$A_2$};
		\node[tokd, right=0mm of u2] (u3) {$\cdots$};
		\node[tokA, right=0mm of u3] (u4) {$A_K$};
		\node[tokB, right=0mm of u4] (u5) {$B_1$};
		\node[tokB, right=0mm of u5] (u6) {$B_2$};
		\node[tokd, right=0mm of u6] (u7) {$\cdots$};
		\node[tokB, right=0mm of u7] (u8) {$B_M$};
		\node[tokA, right=0mm of u8, minimum width=0.9cm] (u9) {$A_{N+1}$};
		\node[tokd, right=0mm of u9] (u10) {$\cdots$};
		\draw[interrupt] ([xshift=0.0cm]u4.north east) ++(0,0.1) -- ++(0,-0.75);
		\node[note, text=red!70!black, anchor=west] at ([xshift=-1.2cm, yshift=-0.65cm]u4.south)
		{$B_1$ arrives ``early'': a synthetic player interruption};
		\node[note, anchor=west, align=left] at (4.1, -1.9)
		{4.\ fine-tune Aria on truncated sequences $\rightarrow$ model learns to absorb an\\
			interrupting theme and still return to A within the global form};
	\end{tikzpicture}
	
	\caption{Three approaches to real-time ABA-form generation. The user performs
		theme A, the model continues it, and the user interrupts with theme B; each
		approach differs in how generation proceeds after the interruption.
		\textbf{(1)~Heuristic cut-and-paste:} the model continues from B alone for a
		random number of measures, after which theme A is restated verbatim.
		\textbf{(2)~Classifier-free guidance:} following \citet{sanchez2024stay}, the
		next-token logits are interpolated between the B-continuation context and
		theme-A conditioning,
		$\tilde{\ell}_t = \ell_t(\cdot \mid \mathrm{ctx})
		+ \gamma(t)\,[\,\ell_t(\cdot \mid \mathrm{ctx}, \text{A})
		- \ell_t(\cdot \mid \mathrm{ctx})\,]$,
		with the guidance weight $\gamma(t)$ increasing on a schedule
		(Figure~\ref{fig:schedules}) so that generation is progressively steered
		back to A.
		\textbf{(3)~Fine-tuning:} existing MIDI files are tagged with section labels, the first A-section is truncated so that $B_1$ mimics a
		player interruption, and Aria is fine-tuned on the resulting sequences to
		incorporate sudden new themes into the larger song structure.}
	\label{fig:baselines}
\end{figure}

Music has typically lacked natural instruction datasets like those developed in language modeling \citep{mishra2022cross, wei2022finetuned} and thus, music models like \textit{Aria} are limited in their instruction-following capabilities. In this work, we seek to fill this gap by experimenting with three primary inference-time and post-training techniques for inducing structural awareness (Figure~\ref{fig:baselines}); each one is inspired by emerging techniques in language modeling: 
\begin{enumerate}
    \item Context surgery: where we directly edit the model's context at different generation steps; 
    \item Classifier-free guidance, where we steer decoding from B back toward A on a schedule;
    \item Fine-tuning on synthetic interruptions mined from real performances. 
\end{enumerate}
 Each method focuses on the simplest version of this interaction: the ABA song structure \citep{schoenberg, caplin1998classical, levine1995jazz}, where each ``A'' and ``B'' represents an equal theme, and the musical line transitions between themes. In our system, the player performs a primary theme, A, and the model continues it; the player then interrupts with a secondary theme, B; the model must respond by developing B while finding its way back to A. The model never supplies a theme of its own, just the connective tissue. 

Our core contribution, in exploring how well these methods induce structural output, is to open a door towards autoregressive music models like \textit{Aria} being more genuinely useful in co-creation contexts.

\section{Method}

Our methods share a common real-time protocol. The base model throughout is \textit{Aria} \citep{bradshaw2025scaling}, a 650M-parameter autoregressive transformer over expressive solo-piano MIDI. Because our system, \textit{Aria-Structure} is real-time, the response must come from a single left-to-right decode: this excludes the plan-then-realize pipelines common in structured generation \citep{wang2024whole}, which compose the whole form before playing a note.

\subsection{Approach 1: context surgery}
The simplest family of methods edits the model's context directly and lets the base model do the rest. In the \textit{snip} variant, once B has sounded, we delete B from the model's context: the model believes it has been playing A all along, and so recovers it naturally --- although the listener, of course, still heard B. In the \textit{cut-and-paste} variant (Figure~\ref{fig:baselines}, panel 1), we do the opposite: we continue from B alone for a random number of measures and then splice A back in verbatim into the context. Both are training-free, and both share the same weakness: nothing steers the transition itself, and the seam between sections may be apparent to the listener. We also run the unmodified base model as a control; it tends to abandon A and wander off with B.

\subsection{Approach 2: classifier-free guidance}
Classifier-Free Guidance (CFG) has emerged in language and language-vision modeling \citep{sanchez2024stay, ho2022classifier, nichol2022glide} as an inference-time method for inducing more natural instruction-following, system-prompt adherence and less hallucinations and wandering. CFG works by generating two logit distributions from the same model and then combining them into a single logit distribution as follows: $\tilde{\ell}_t = \ell_t(\cdot \mid \mathrm{ctx}) + \gamma(t)[\ell_t(\cdot \mid \mathrm{ctx}, \mathrm{A}) - \ell_t(\cdot \mid \mathrm{ctx})]$, where $\ell_t(\cdot \mid \mathrm{ctx}, \mathrm{A})$ refers to the logits generated with respect to the previous generation (i.e. \textit{ctx}) \textit{and} the prompt (i.e. \textit{A}) while $\ell_t(\cdot \mid \mathrm{ctx})$ refers to the logits generated \textit{just} with respect to the previous generation. Because of CFG's success, it has been widely incorporated into leading language and image libraries \citep{wolf2020transformers, vonplaten2022diffusers}, however, despite its ubiquity in language modeling and its standard use in audio-domain music generation \citep{copet2023simple}, we are not aware of prior work applying it to steer thematic development in autoregressive symbolic music models. Following \citet{sanchez2024stay}, we implement CFG in \textit{Aria-Structure} by decoding with two musical logit streams --- one conditioned on the live B-continuation context, one on theme A. In the \textit{static} variant $\gamma$ is constant; in the \textit{scheduled} variant $\gamma(t)$ starts at zero (the model sits with B), holds, and then ramps toward A over the course of the response (Figure~\ref{fig:schedules}). Two hyperparameters shape the schedule: how long to hold on B, and by what fraction of the response the guidance should be fully committed to A. This family, like the first, requires no training and runs on the base model.

\subsection{Approach 3: fine-tuning on synthetic interruptions}
\label{sec:finetune}
The third family teaches the behavior directly by finetuning the base model, analogous to \textit{post-training} in language models \citep{ouyang2022training}. This approach needs training examples of the shape [theme, interruption, grounded return], and no such dataset exists, so we construct one from real performances (Figure~\ref{fig:baselines}, panel 3). 

To do this, we take note-aligned score--performance pairs (PianoCoRe-A, largely in-distribution for Aria), run exact point-set pattern discovery (COSIATEC; \citealp{meredith2013cosiatec}) on the clean scores to tag sectional structure, and warp the section boundaries onto the human performance through the per-note alignment. (We found approximate methods --- chroma clustering and self-similarity segmentation \citep{foote1999visualizing} applied directly to performances --- too unreliable to build training data on.) We then truncate the first A-section so that the B-section arrives early: to the model, $B_1$ now looks exactly like a player interruption. A \texttt{<RETURN>} cue token, in the spirit of control codes \citep{keskar2019ctrl}, marks where the return begins.

Two important details of the recipe: first, the \textit{target}: our early fine-tunes used stitched-together A/B/A fragments as targets. The hard seams, we found, taught the model to produce musically garbled output. Rebuilding the target as the performer's real, continuous B$\rightarrow$A window fixes this. Second, the \textit{strength}: we sweep from updating only the \texttt{<RETURN>} token embedding (zero transformer layers touched) up through the top four layers. We train two behaviors: \textit{snapback}, which returns to A immediately and drops B, and \textit{transition}, which develops B briefly and then eases home. Even after these adjustments, the aligned corpus is small and narrow, and the fine-tune it produces (\textit{cont2} in Table~\ref{tab:results}) does not beat the base model. Our final fine-tune therefore drops the score--performance alignment and mines training data directly from Aria's own pretraining corpus of raw performances: a transposition-invariant self-similarity matrix proposes A/B/A restatements, a strict chroma-and-melody gate keeps only the clean ones, and an \texttt{<INT>} token marks the moment the interruption begins. There is no return cue --- when to come home is left for the model to learn. We train a short ($\sim$4s) and a long ($\sim$18s) interruption regime; these are the \textit{transition (short/long)} models of Table~\ref{tab:results}.

\subsection{Evaluation}

Our primary \textit{offline} metric is to measure the similarity of the model's response to the theme A minus its similarity to a \textit{random} theme drawn from another piece; this is to prevent the model from simply generating generic material that resembles everything.\footnote{Absolute similarity alone can reward genericness; only correct $\gg$ random is evidence of piece-specific return.} Similarity is computed over chroma, skyline-melody, contour and rhythm features.\footnote{We caution against interval-bigram similarity, which we find underperforms for polyphony (i.e. onset-sorting scrambles chords) and made real effects look null in our early experiments.} Additionally, we track coherence with simple surface statistics (we report mean melodic leap size, or the semitones between consecutive skyline notes \cite{huron2006sweet, yang2020evaluation})\footnote{In addition, we track big leap rate (i.e. fraction of melodic intervals larger than an octave) \cite{vonhippel2000skips}; IOI CV (i.e. Coefficient of Variation of Inter-Onset Intervals) \cite{patel2003empirical}; Off-key rate (fraction of notes outside the best-fitting major scale \cite{krumhansl1990cognitive}).}.

We run two blind \textit{online} listening studies over full rendered takes: a yes/no study (84 clips: 7 methods $\times$ 12 held-out pieces; after the interruption, does the response return to the opening theme?) and a pairwise study (60 forced choices between two methods' responses to the same theme and interruption, ties allowed). Three musically-trained raters completed both studies in full; we report win-rates with ties as half wins and Cohen's $\kappa$ for agreement.

\section{Results}

Three musically-trained raters completed both studies. On the pairwise study, agreement is moderate: Cohen's $\kappa = 0.41$ over all 60 comparisons (67\% raw), $\kappa = 0.44$ excluding ties. Our offline return metric tracks the pooled human yes-rates at Spearman $\rho = 0.84$ (exact permutation $p = 0.014$, $n = 7$ methods), which is what lets us use it as a cheap proxy during development. We find the following results:

\newcommand{\best}[1]{\cellcolor{blue!12}\textbf{#1}}
\begin{table}[t]
  \centering
  \small
  \renewcommand{\arraystretch}{1.15}
  \begin{tabular}{@{}llccccc@{}}
    \toprule
    & & \multicolumn{3}{c}{\textbf{Offline evaluation}} & \multicolumn{2}{c}{\textbf{Online evaluation}} \\
    \cmidrule(lr){3-5} \cmidrule(l){6-7}
    Family & Method & Spec.\ gap $\uparrow$ & Return $\uparrow$ & Leap (st) $\downarrow$ & Return $\uparrow$ & Win-rate $\uparrow$ \\
    \midrule
    Control   & base               & $+0.07$      & 58\%          & 6.6          & 33\%          & 0.40 \\
    \addlinespace[2pt]
    Heuristic & snip               & $+0.03$      & 58\%          & 6.3          & 38\%          & 0.46 \\
    \addlinespace[2pt]
    CFG       & cfg-static         & $+0.03$      & 67\%          & \best{4.4}   & 58\%          & 0.50 \\
              & cfg-sched          & $+0.05$      & 50\%          & 6.1          & 42\%          & \best{0.75} \\
    \addlinespace[2pt]
    Fine-tune & transition (short) & \best{+0.15} & \best{92\%}   & 5.4          & 63\%          & 0.64 \\
              & transition (long)  & $+0.10$      & 71\%          & 6.4          & \best{67\%}   & \best{0.75} \\
              & cont2              & $+0.03$      & 42\%          & 6.7          & \phantom{0}8\% & 0.12 \\
    \bottomrule
  \end{tabular}
  \par\smallskip
  \vspace{.15cm}
  \caption{Main results across the seven evaluated method variants; best value per column is bold and shaded. \textit{Offline} (24 takes per method: 8 pieces $\times$ 3 takes): \textbf{Specificity Gap} is skyline-melody similarity \cite{uitdenbogerd1999melodic} of the response to the \textit{correct} theme A minus similarity to a \textit{random} theme; \textbf{Return} is the fraction of takes whose late window stays similar to A; \textbf{Leap} is the mean melodic interval in semitones (lower = smoother surface). \textit{Online} (three raters, pooled): \textbf{Return} is the yes-rate to ``does the response return to the opening theme?'' (24 judgments per method); \textbf{Win-rate} is the blind pairwise preference rate with ties as half.%
  }
  \label{tab:results}
\end{table}

\paragraph{Finetuning and Inference-time Guidance creates structure.} Fine-tuning on interruption data enabled the model to return to primary \textbf{A} themes most convincingly across the most measurements (a win-rate of 75\%; an offline specificity gap of $+0.10$ to $+0.15$) followed by CFG (Table~\ref{tab:results}). Each method generated a \textit{partial} return rather than an exact note-for-note restatement. While not optimal from a music-theory standpoint \cite{schoenberg}, our human raters appreciated this over more exact restatements, which sounded artificial.

\paragraph{The data recipe matters more than the tuning strength.} Our early fine-tunes produced jumbled output. Improving training data, we found, had the most impact. Switching to the performer's real B$\rightarrow$A transition window, taken as one unbroken slice, helped the model produce coherent output at every strength we tried.%

\paragraph{The lightest touch was enough.} Teaching the model only a novel \texttt{<RETURN>} token embedding, without changing any transformer layers, triggers the return without any damage to the base model's musicality. The base model likely already has the ability to recall its context; the token just tells it when. Additionally, we find that fine-tune strength buys marginal return strength at a cost in rhythmic regularity that degrades performance.

\paragraph{Training-free steering is a credible alternative.} Scheduled classifier-free guidance gives a coherent, single-shot response with a controllable trajectory (stay with B for a while, then move back toward A) with no training at all, and static guidance behaves similarly with less shape. The snip heuristic recovers the theme, but its transitions are as abrupt as the method implies, discarding B rather than developing it. In the preference study, listeners ranked the transition fine-tunes and cfg-sched at the top (win-rates 0.64--0.75, though cfg-sched appears in few comparisons), snip near the base control (0.46 vs.\ 0.40), and cont2 far below everything (0.12). cfg-static returns reliably (67\% offline return, 58\% human return, and the lowest mean leap), yet wins only half its comparisons; returning and returning \textit{musically} are not the same thing.

\section{Related Work}
Music generation systems for live co-creation with human musicians typically envision a \textit{co-equal} musical \textit{jamming partner} \citep{pachet2003continuator, benetatos2020bachduet, wu2024adaptive, blanchard2025jam_bot}: the user supplies musical content, and the model offers ideas that build off, complement, and expand. We see a second need: the human is the supplier of original thoughts and the model fills the role of the ``stitcher,'' an \textit{implementation partner} who receives several primary themes and assembles them into a cohesive whole. Such a distinction parallels the distinction in language models between (a) a conversational agent that acts as a co-equal in proposing, suggesting and challenging plans and (b) a writing assistant that takes an outline or a \textit{discourse structure}, infills sections and turns it into a larger cohesive story \citep{yao2019plan, rashkin2020plotmachines, yang2022re3, yang2023doc, spangher2022sequentially}. 

The closest ancestor to our task in music is the Theme Transformer \citep{shih2022theme}, which conditions generation on a single theme that must recur. It has no notion of a second, interrupting theme. The Anticipatory Music Transformer \citep{thickstun2024anticipatory} conditions a decoder-only model on fixed future events, which solves the landing problem but not the form problem; music infilling systems \citep{hadjeres2021piano, malandro2023composers, tan2022melody, guo2022musiac} generate between fixed anchors but only offline and across short spans. Systems that make form explicit such as hierarchical whole-song generation \citep{wang2024whole, dai2021controllable}, segment-factorized generation \citep{chen2025segment}, constraint-based structured generation \citep{herremans2019morpheus}, and control signal-guided generation \citep{wu2024music, caren2020troco, tan2020music} plan the piece before playing a note, which the real-time setting forbids. A recent survey \citep{bhandari2024motifs} names the development of themes across extended compositions as an open problem; our contribution is to target its most minimal real-time instance.

\section{Discussion and Conclusion}

The \textit{Aria-Structure} system attempts to increase player agency in music-modeling generative systems. The player provides the themes while the model is tasked with assisting in form. \textit{Aria-Structure} supports multi-turn interaction and interruption. We think this division of labor (i.e. human as thematic author and machine as structural implementer) is an underexplored alternative to the co-equal jamming partner and one that working musicians may actually prefer.

To achieve these technical designs, we incorporated techniques that have been explored in language modeling but not yet in symbolic musical modeling: inference-time adjustments (i.e. context-surgery and CFG) and post-training interventions. For CFG and post-training, our results show initial signs of success. We see more work to be done in synthetic data: smart ablations targeted at larger scale can enable more NaturalInstructions-like datasets \citep{mishra2022cross}. Additionally, different interpolation schedules and surgeries, perhaps set by users and perhaps even set by other technologies like language models, might allow for more fine-grained alterations. Ours, as such, is a first step in exploring these techniques.

There are limits. Firstly, the return is partial: we attempted to force the model to return effectively to initial prompts, but often the models continue to wander despite this, and the primary prompts are not repeated measure-by-measure. Secondly: we handle exactly one interruption --- ternary form --- whereas a rondo or a sonata would demand several, with memory of each. Our guidance schedules are hand-designed, whereas in naturalistic human co-creation settings they might be learned or even conducted by the player in real-time. Finally, everything here is solo piano, single-shot, and GPU-bound; a stage-ready system will need to stream.

\begin{ack}
Alexander Spangher was supported by a Stanford SAIL and Stanford HAI fellowship. Matthew Caren is supported by the Hertz Foundation through an ADI Fellowship.
\end{ack}

\bibliographystyle{unsrtnat}
\bibliography{references}

\appendix

\section{The seven method variants}
\label{app:methods}

Table~\ref{tab:methods} details the seven concrete variants evaluated in this
paper, grouped by family, along with the closest existing methods we are aware
of in the literature. Inference-time knobs shared across methods: seconds of
theme and interruption used as context, response length, and sampling
temperature; the CFG variants additionally expose guidance strength
($\gamma$), and the scheduled variant the hold and arrival points of the
schedule (Figure~\ref{fig:schedules}).

\begin{table}[h]
  \caption{Extended description of the seven method variants. cont2 is trained
  on the synthetic interruption data of Section~\ref{sec:finetune} and uses the
  \texttt{<RETURN>} cue token; the transition variants are trained on
  structures mined from real performances and use an \texttt{<INT>} marker at
  the interruption's onset; all inference-time variants run on the frozen base
  model.}
  \label{tab:methods}
  \centering
  \footnotesize
  \begin{tabular}{@{}lp{4.7cm}p{4.9cm}@{}}
    \toprule
    Method & What it does & Closest prior work \\
    \midrule
    \multicolumn{3}{@{}l}{\textit{Fine-tuned (trained to return to the theme)}} \\
    \midrule
    transition (short) &
    Develops B briefly, then eases back to A. Trained on A/B/A structures
    mined from raw performances (self-similarity proposal, chroma-and-melody
    gate), \texttt{<INT>} marking the interruption's onset; the short regime
    trains on $\sim$4s interruptions. &
    Theme-conditioned generation with enforced recurrence
    \citep{shih2022theme}; control codes as trained trigger tokens
    \citep{keskar2019ctrl}. \\[2pt]
    transition (long) &
    Same recipe trained on $\sim$18s interruptions, for a partner who
    develops their new idea at length before the return. &
    Same as above. \\[2pt]
    cont2 &
    The synthetic recipe of Section~\ref{sec:finetune}: aligned
    score--performance data, a single continuous cut, \texttt{<RETURN>} at the
    cut. Capped by the small aligned corpus; kept as the synthetic-data
    baseline. &
    Control codes \citep{keskar2019ctrl}; the recipe itself is closest to
    anticipation-style infilling data construction
    \citep{thickstun2024anticipatory}. \\
    \midrule
    \multicolumn{3}{@{}l}{\textit{Inference-time (no training; frozen base model)}} \\
    \midrule
    cfg-sched &
    Two-stream decoding; guidance toward A follows a time-varying schedule
    $\gamma(t)$ that holds on B and then ramps home
    (Figure~\ref{fig:schedules}). &
    Classifier-free guidance for LMs \citep{sanchez2024stay}, originating in
    diffusion \citep{ho2022classifier} and used in music audio
    \citep{copet2023simple}; we are not aware of prior \emph{scheduled}
    guidance for thematic return in symbolic music. \\[2pt]
    cfg-static &
    Same two-stream decoding with constant $\gamma$; a steady pull toward A
    for the whole response. &
    Direct application of \citet{sanchez2024stay} to the interruption
    setting. \\[2pt]
    snip &
    After B has sounded, deletes B from the model's context, so the model
    recovers A as if never interrupted; the listener still heard B. &
    No direct precedent we know of; context-editing kin of retrieval-and-splice
    stitching \citep{zhao2021accomontage}. The cut-and-paste heuristic of
    Figure~\ref{fig:baselines}(1) is its mirror image. \\
    \midrule
    \multicolumn{3}{@{}l}{\textit{Control}} \\
    \midrule
    base &
    Unsteered continuation from the full context; tends to abandon A and
    wander onto B. &
    The drift failure mode documented by \citet{shih2022theme}. \\
    \bottomrule
  \end{tabular}
\end{table}

\section{Classifier-free guidance schedules}
\label{app:schedules}

\begin{figure}[t]
  \centering
  \begin{tikzpicture}[font=\footnotesize, >=Latex]
    \node at (5.6, 3.4)
      {CFG \cite{sanchez2024stay}: $\tilde{\ell}_t \;=\; \ell_t(\cdot \mid \mathrm{ctx})
        \;+\; \gamma(t)\,\bigl[\,\ell_t(\cdot \mid \mathrm{ctx},\,\mathrm{A})
        \;-\; \ell_t(\cdot \mid \mathrm{ctx})\,\bigr]$};
    \draw[->, black!70] (0,0) -- (6.7,0)
      node[below=1mm, pos=0.5] {$t$ since interruption};
    \draw[->, black!70] (0,0) -- (0,2.7) node[left] {$\gamma(t)$};
    \draw[black!50, densely dotted] (0,2.2) -- (6,2.2);
    \node[left, black!70] at (0,2.2) {$\gamma_{\max}$};
    \draw[black!50, densely dotted] (6,0) -- (6,2.2);
    \node[below, black!70] at (6,0) {$t_{\text{return}}$};
    \draw[thick, gray!80, dashed]   (0,0) -- (3,0) -- (3,2.2) -- (6,2.2);
    \draw[thick, blue!60!black]     (0,0) -- (6,2.2);
    \draw[thick, green!50!black]    (0,0) .. controls (0.9,1.6) and (2.6,2.2) .. (6,2.2);
    \draw[thick, orange!80!black]   (0,0) .. controls (3,0)     and (3,2.2)   .. (6,2.2);
    \draw[thick, purple!70!black]   (0,0) .. controls (3.6,0.1) and (5.3,0.6) .. (6,2.2);
    \begin{scope}[shift={(7.6,0.2)}, every node/.style={anchor=west, font=\footnotesize}]
      \draw[thick, green!50!black]  (0,2.2) -- (0.55,2.2); \node at (0.7,2.2) {early (concave)};
      \draw[thick, blue!60!black]   (0,1.7) -- (0.55,1.7); \node at (0.7,1.7) {linear};
      \draw[thick, orange!80!black] (0,1.2) -- (0.55,1.2); \node at (0.7,1.2) {sigmoid (ease-in-out)};
      \draw[thick, purple!70!black] (0,0.7) -- (0.55,0.7); \node at (0.7,0.7) {late (convex)};
      \draw[thick, gray!80, dashed] (0,0.2) -- (0.55,0.2); \node at (0.7,0.2) {step};
    \end{scope}
  \end{tikzpicture}
  \caption{Classifier Free Guidance schedules for $\gamma(t)$ hyperparameter, approach (2) of Figure~\ref{fig:baselines}. The schedule governs how
  quickly generation is steered from the B-continuation back toward theme A
  after the interruption: concave schedules return to A early, convex
  schedules delay it. A step schedule (dashed line) approximates the heuristic cut-and-paste baseline of approach (1) in
  Figure~\ref{fig:baselines}: both switch to A at a single moment, though by conditioning rather than verbatim splicing.}
  \label{fig:schedules}
\end{figure}
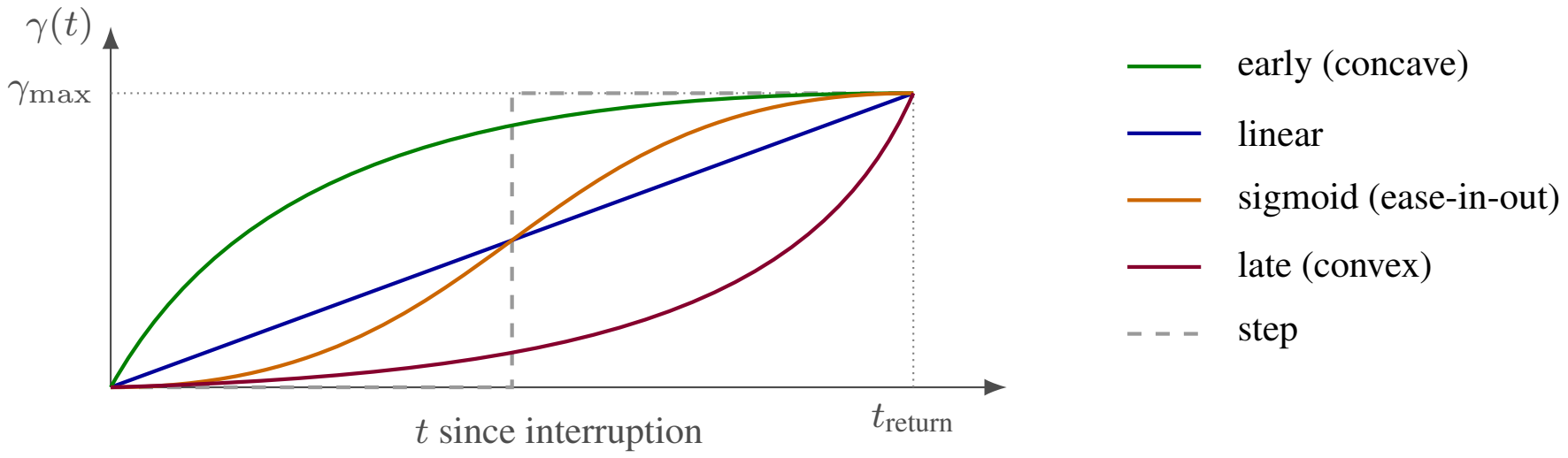

CFG decodes with two logit streams from the same frozen model: one conditioned
only on the live context, which at the moment of the response ends in B, and
one additionally conditioned on theme A. At every decoding step the two are
mixed by the equation at the top of Figure~\ref{fig:schedules}, and $\gamma$
is the mixing knob: at $\gamma = 0$ the model simply continues B, as if it had
never been reminded of A; at $\gamma = 1$ it follows the A-conditioned stream;
values in between interpolate, and values above 1 extrapolate away from the
unconditioned stream. Because $\gamma$ is set independently at each step, a
schedule $\gamma(t)$ amounts to a plan for the whole response: how long to sit
with the interruption, when to begin drifting home, and how fast to arrive.

The shapes in Figure~\ref{fig:schedules} are the plans we tried. A
\textit{concave} schedule commits to A early and spends the rest of the
response settling in; a \textit{convex} one develops B at length and rushes
home late; \textit{linear} splits the difference; the \textit{sigmoid}
(ease-in-out) avoids an audible kink at either end, and is the shape our
cfg-sched variant uses, with two hyperparameters: the fraction of the response
to hold on B before guidance starts rising, and the fraction by which it
should be fully committed to A. The \textit{step} schedule is the degenerate
case --- guidance jumps from 0 to $\gamma_{\max}$ at a single moment --- and
is the closest guidance-space analogue of the cut-and-paste heuristic of
Figure~\ref{fig:baselines}(1): both switch allegiance to A at one moment,
though cut-and-paste splices A verbatim into the context while step guidance
only conditions on it. The static variant is the other degenerate case, a
flat schedule with $\gamma$ at full strength for the whole response; as
Table~\ref{tab:results} shows, it returns reliably by the offline measures but
listeners only rate it even --- steady pull toward A does not leave room to
develop B first.

\end{document}